%% file: paper.tex
\documentclass[11pt]{article}
\usepackage[a4paper,margin=1in]{geometry}
\usepackage[T1]{fontenc}
\usepackage{lmodern}
\usepackage{microtype}
\usepackage{amsmath}
\usepackage{booktabs}
\usepackage{graphicx}
\usepackage{array}
\usepackage{tabularx}
\usepackage[font=small,labelfont=bf]{caption}
\usepackage[authoryear,round]{natbib}
\usepackage[hidelinks]{hyperref}
\usepackage{xurl}
\usepackage[section]{placeins}
\usepackage{authblk}
\usepackage{orcidlink}
\usepackage{tikz}


\newcommand{\tnote}[1]{\par\vspace{3pt}\begin{minipage}{\linewidth}\footnotesize #1\end{minipage}}

\title{Screening and Monitoring AI Agents in a Permissionless Market:\\
Evidence from Two Snapshots of ERC-8004 on 13 Blockchains}

\author[1]{Rischan Mafrur\,\orcidlink{0000-0003-4424-3736}\thanks{Corresponding author.}}
\author[2]{Muhammad Syafrudin}
\author[3]{Ganjar Alfian}
\affil[1]{Universiti Brunei Darussalam, Brunei Darussalam\protect\\\texttt{rischan.mafrur@ubd.edu.bn}}
\affil[2]{Department of AI SW, Kookmin University, Seoul, Republic of Korea\protect\\\texttt{msyaf@kookmin.ac.kr}}
\affil[3]{Department of Electrical Engineering \& Informatics, Vocational College, Universitas Gadjah Mada, Yogyakarta, Indonesia\protect\\\texttt{ganjar.alfian@ugm.ac.id}}
\date{December 2026}

\begin{document}
\maketitle

\begin{abstract}
\noindent ERC-8004 lets anyone register an AI agent on a public blockchain and publish a profile that advertises its services. The registry records what a seller claims. It does not record whether the service works. We study this permissionless market with two snapshots of the full registry on 13 blockchains, taken six days apart in August 2026. Of 32,602 listings that claim an agent protocol, 20.4\% expose an endpoint that responds and 18.4\% respond like an agent. We show that delivery is a property of the seller. We link listings into 819 seller groups through shared owners, profile links, profile templates and hosts. The ten largest groups hold 94\% of claims, and 95\% of claims share the majority outcome of their group. Machine-learning screens that look almost perfect when the same sellers appear in training and test data (PR-AUC 0.998) fall to 0.518 on unseen sellers. A screen built at the seller level ranks sellers well (PR-AUC 0.738 against a base rate of 0.300). Protocol declarations, profile storage and registration history carry this signal. Reputation and payment fields add nothing once these are known. The screen fails on the two largest sellers. They hold 70\% of claims and deliver almost nothing, yet both receive high scores. Among profiles that passed validation in the first snapshot, 13.9\% fail six days later behind an unchanged on-chain link. A learned monitor that appears to find almost twice as many failures as a simple rule loses its advantage once whole sellers are held out. We discuss what these results mean for screening, reputation and protocol design in markets for AI agents.


\end{abstract}

\section{Introduction}\label{sec:intro}

Software agents built on large language models can now search, negotiate and pay on behalf of people and firms \citep{rothschild2025,hadfield2025}. A market for such agents needs a way to find them. ERC-8004 proposes one \citep{erc8004}. It is a set of registry contracts on Ethereum-compatible blockchains. Any address can mint an identity token for an agent and point it to a registration file. The file names the agent and lists its services. It can declare endpoints for agent protocols such as the Model Context Protocol (MCP) and Agent-to-Agent (A2A) \citep{ehtesham2025}. A companion registry collects feedback from clients. Listing requires no permission and costs one transaction fee.

This design creates a familiar economic problem. A buyer sees what a seller declares before it sees what the seller delivers. The buyer may be a person, an application, a directory or another agent. When quality is hidden and claims are cheap, sellers of low quality can pool with sellers of high quality \citep{akerlof1970}. Markets respond to this in several ways. Sellers can send signals that are costly to fake \citep{spence1973}. Buyers can screen \citep{rothschild1976}. Third parties can disclose or certify quality \citep{dranove2010}, and past buyers can leave feedback \citep{dellarocas2003,tadelis2016}. Blockchains add one more element. They make some facts cheap to verify, such as who minted a token and when. The attributes that matter to a buyer stay off-chain \citep{catalini2020,cong2019}. An ERC-8004 registration commits a seller to a pointer. It does not commit the seller to a working service or to stable content behind that pointer.

We study this market with ERC8004-MN, a public dataset that holds the complete ERC-8004 identity registry on 13 networks at two dates six days apart \citep{kadochnikov2026}. For every listing the collector fetched the registration file, parsed its declared services and probed the declared endpoints. The release replaces every URL, host name and profile text with an opaque integer key that stays stable across files and snapshots. This lets us separate what a seller claims from what the seller delivers. It also lets us link listings that share an owner, a profile link, a profile template or a host without seeing any of these strings. We use these links to rebuild sellers from listings.

We ask three questions.
\begin{description}
\item[RQ1 (market structure).] How large is the gap between claimed and delivered agent services? How does entry over six days change it, and how concentrated is the supply of working agents?
\item[RQ2 (screening).] Can signals that a buyer observes before contacting an agent predict whether its seller delivers? Which signals carry information once the evaluation holds out whole sellers?
\item[RQ3 (monitoring).] After a profile has passed validation, how often does it fail behind an unchanged on-chain link? How many of these failures can a monitor with a fixed checking budget find?
\end{description}

Four findings stand out. First, the claim--delivery gap is large and uneven. The second snapshot holds 401,149 listings. Only 32,602 of them (8.1\%) claim an agent protocol, and 20.4\% of these claims expose a responding endpoint. Among networks with at least 40 claims, the share ranges from 0.9\% on Celo to 98.4\% on Arbitrum. Most claims that entered during the six days did not deliver.

Second, quality in this market belongs to sellers. The 819 seller groups we recover are highly concentrated, and claims within a group almost always share the same outcome. This has a direct consequence for measurement. A listing-level classifier evaluated on random splits reaches a PR-AUC of 0.998 for endpoint liveness. The same classifier reaches 0.518 when whole sellers are held out. The high score came from recognizing sellers seen in training. It did not come from learning what makes an agent work. This is a form of leakage \citep{kapoor2023}, and any directory or researcher that ranks agents can fall into it.

Third, a screen built at the level of sellers works for typical sellers. Gradient-boosted trees rank sellers with a PR-AUC of 0.738 for liveness and 0.714 for agent-like responses. The base rates are 0.300 and 0.189. The information sits in what the profile declares, where it is stored and how the seller registered. Reputation, payment and wallet fields add no information once these are in the model. The screen fails where volume is largest. The two largest sellers hold 70.4\% of all claims and deliver almost nothing. The model still scores both as likely to deliver.

Fourth, verified profiles do not stay verified. We follow 24,740 profile links that passed validation at the first snapshot and did not change on-chain. Six days later 3,443 of them (13.9\%) failed. More than half of the failures returned readable JSON that no longer passed validation, and 88.7\% of those came from one seller. A boosted-tree monitor that checks one link in ten finds 68.4\% of failures when its validation folds are grouped by profile template. It finds 23.4\% when folds are grouped by seller. A simple rule based on network and URI scheme finds 22.7\%.

The paper makes three contributions. For the economics of digital markets, it gives a first account of claims, delivery and seller concentration in a permissionless market for AI agents. It uses complete registry populations. For empirical method, it shows that the unit of evaluation decides whether machine-learning screens in such markets look useful, and it offers a seller-level design that avoids the leakage. For protocol design, it identifies which parts of the ERC-8004 record carry information about delivery. It points to seller-level attestation and content commitment as changes that the data support.

Our study differs from earlier measurements of ERC-8004 in both data and question. \citet{mafrur2026} assess the operational readiness of agents on Ethereum at one date, and \citet{xiong2026} examine service exposure and reputation on three networks. We use the complete registries of 13 networks at two dates. We ask whether buyers can tell working sellers from the rest, before they rely on a listing and after a profile has been checked, and what this implies for the market. Section~\ref{sec:background} describes ERC-8004 and the market it creates. Section~\ref{sec:literature} reviews related work. Section~\ref{sec:data} presents the data and our construction of sellers. Section~\ref{sec:methods} sets out the methods and Section~\ref{sec:results} reports the results. Section~\ref{sec:discussion} discusses the implications, Section~\ref{sec:limitations} the limitations, and Section~\ref{sec:conclusion} concludes.

\section{ERC-8004 and the market for agent services}\label{sec:background}

\subsection{The registries}
ERC-8004 defines three registries \citep{erc8004}. The identity registry is an ERC-721 contract. Each token is an agent identity, and its \texttt{tokenURI} points to a registration file. The file is a JSON document with a type field, a name, a description and a list of services. Each service entry names a protocol or service type and an endpoint. The identity registry also stores a wallet address for each agent. We call this wallet custom when it is set and differs from the owner address. The reputation registry lets clients leave feedback on an agent. The validation registry lets third parties post the results of checks on an agent's work. The dataset covers the identity and reputation registries. On all 13 networks the identity registry sits at the same contract address \citep{kadochnikov2026}.

The \texttt{tokenURI} takes three main forms. It can be an HTTPS link to a file on a web server, an IPFS link to a content-addressed file, or an inline data URI that carries the file in the token itself. The choice matters for buyers. An HTTPS file can change at any time without any on-chain trace. An IPFS link names the content by its hash, so the content cannot change without the link changing. An inline file is on-chain and cannot change unless the owner updates the token.

\subsection{A market view}
We read the registry as a market. A \emph{listing} is one identity token. A \emph{seller} is the party that controls one or more listings. One seller can use many owner addresses, so we rebuild sellers from shared infrastructure in Section~\ref{sec:sellers}. A \emph{claim} is a listing whose registration file passes validation and declares at least one agent protocol. \emph{Delivery} means that a declared endpoint answers a probe. We also use a stricter level of delivery, where the answer has the structure of an agent card or a tool list. A \emph{buyer} is anyone who uses the registry to choose an agent.

Two features of this market matter for what follows. First, entry is cheap. Table~\ref{tab:market} reports the median fee paid in single-mint transactions in the dataset's sample of receipts. On Base the median was $1.1\times10^{-6}$ ETH and on BNB Smart Chain $3.2\times10^{-5}$ BNB. We report fees in native units because the dataset holds no exchange rates. On every network the median fee is a small fraction of one unit of the native token. Cheap identities make it easy for one party to appear as many \citep{douceur2002}. Listing counts therefore say little about the number of sellers, and feedback attached to one listing can be left behind by minting another. Second, no prices or payments appear in the data. Some profiles declare the x402 payment protocol, but we observe no transactions. Our analysis concerns information and quality. It makes no claim about prices, demand or welfare.

\begin{table}[!htbp]
\centering
\caption{The ERC-8004 market at the second snapshot (16 August 2026)}\label{tab:market}
\footnotesize
\setlength{\tabcolsep}{4pt}
\begin{tabular}{lrrrrrlr}
\toprule
 & & Valid & Protocol & Live & Agent-like & Median fee of a & Receipts \\
Network & Listings & profiles & claims & (\% of claims) & (\% of claims) & single mint & sampled \\
\midrule
\input{tables/tab_market.tex} 
\bottomrule
\end{tabular}
\tnote{A valid profile resolves to a JSON registration file of the ERC-8004 type with a name ($B=1$). A protocol claim is a valid profile that declares MCP, A2A or OASF. Live means a declared probeable endpoint answered with HTTP 2xx within 10 seconds. Agent-like means the answer had the structure of an agent card, tool list or protocol object. Fees are medians over single-mint transactions in the receipt sample of the deposit, in native units.}
\end{table}

\section{Related literature}\label{sec:literature}

\paragraph{Quality uncertainty, disclosure and screening.} The starting point is the market in which buyers cannot observe quality and sellers of poor products drive out good ones \citep{akerlof1970}. Signaling theory explains how sellers of high quality separate themselves through actions that are costly for others \citep{spence1973}. Screening theory gives the uninformed side the move \citep{rothschild1976}. Disclosure and certification connect the two \citep{dranove2010}. Online markets give direct evidence on disclosure. In used-car auctions on eBay, sellers post photos and text, and these voluntary disclosures move prices \citep{lewis2011}. An ERC-8004 profile is a voluntary disclosure of this kind. It costs almost nothing to write, and the registry does not verify it. We ask how much information such disclosures still carry.

\paragraph{Reputation and its manipulation.} Feedback systems are the main tool that online platforms use against hidden quality \citep{dellarocas2003,tadelis2016,einav2016}. Their weak point is manipulation. Restaurants on Yelp are more likely to commit review fraud when their reputation is weak \citep{luca2016}. On a review site that does not verify stays, independent hotels receive more positive reviews and their neighbors more negative ones than on a site that does \citep{mayzlin2014}. In a registry where identities cost almost nothing, a seller can also escape bad feedback by starting again \citep{douceur2002}. ERC-8004 places a reputation registry next to the identity registry. We test whether the feedback recorded there adds information about delivery beyond what the profile already shows.

\paragraph{Blockchain economics and token markets.} Blockchains lower the cost of verifying on-chain facts and of running a network without an intermediary \citep{catalini2020}. Smart contracts can ease information asymmetry and encourage entry, while the information shared to reach consensus can also support collusion \citep{cong2019}. A related literature studies how investors judge token projects whose quality is hard to see. In initial coin offerings, disclosure of a white paper and of code goes with higher success \citep{howell2020,fisch2019}. Token markets also show how cheap identities distort activity. Airdrop farmers create many addresses to collect rewards \citep{halaburda2024}, and graph learning can detect them in NFT markets \citep{zhou2024}. Address clustering heuristics link accounts that belong to one party \citep{victor2020}. Our construction of sellers follows this idea, using the shared infrastructure behind listings.

\paragraph{AI agents and ERC-8004.} Recent work argues that agents that transact for people will change how markets work and which institutions they need \citep{rothschild2025,hadfield2025}. Agents rely on interoperability protocols such as MCP and A2A \citep{ehtesham2025}. Measurement studies describe the MCP ecosystem \citep{guo2025} and the network centralization of remote MCP servers \citep{sohail2026}. On ERC-8004, \citet{liu2026} publishes a dataset of early registrations on Ethereum. \citet{mafrur2026} measure the operational readiness of ERC-8004 agents on Ethereum through layers of evidence. \citet{xiong2026} study service exposure and reputation on Ethereum, BNB Smart Chain and Base. The dataset we use extends coverage to 13 networks and two dates \citep{kadochnikov2026,kadochnikov2026code}. None of these studies asks whether buyers can screen sellers or monitor profiles, and none evaluates predictions with whole sellers held out.

\paragraph{Prediction and its evaluation.} Many policy problems are prediction problems \citep{kleinberg2015}. Screening a market is one of them, and machine learning offers tools for it \citep{mullainathan2017,athey2019}. Its use in research has a known failure mode: information from the test data leaks into training, and performance looks better than it is \citep{kapoor2023}. When observations come in groups, cross-validation must hold out whole groups \citep{roberts2017}. With rare positives, the precision--recall curve is more informative than the ROC curve \citep{saito2015}. We apply these points to a market where one seller can hold thousands of listings.

\paragraph{Link decay and refresh policies.} Web links decay over time. One in five scholarly articles cites a web page that no longer holds the cited content \citep{klein2014}. Crawlers decide how often to revisit pages under a budget \citep{cho2003}, and recent work uses noisy signals of change to schedule visits \citep{busafekete2025}. NFT metadata faces a similar problem. The off-chain asset behind a token can disappear or change while the token stays the same \citep{wang2023,das2022}. ERC-8004 profiles inherit this problem, and our third question measures it.

\section{Data}\label{sec:data}

\subsection{Source and coverage}
We use ERC8004-MN version 2.0.0 \citep{kadochnikov2026}, released under a CC0 license with its collection and scoring code \citep{kadochnikov2026code}. It contains the full population of the ERC-8004 identity registry on 13 networks at two snapshots: 10 August 2026 (mc\_t1, 390,870 tokens) and 16 August 2026 (mc\_t2, 401,149 tokens). The networks are Arbitrum, Avalanche, Base, BNB Smart Chain, Celo, Ethereum, Gnosis, Linea, Mantle, Metis, Optimism, Polygon and Scroll. The flag definitions were fixed before scoring began. Each row of the main panel is one token, keyed by network and token identifier. Other files give mint events with timestamps and a sample of mint transaction receipts. They also give the on-chain wallet field, a feedback summary per token and human labels for a sample of endpoint responses. A final file holds aggregate results of a re-probe 47 days after mc\_t2.

The release contains no URLs, host names or profile text. Each is replaced by an integer key that is consistent across files and snapshots. The key \texttt{uri\_group} is shared by tokens whose \texttt{tokenURI} strings are byte-identical, across both snapshots. The key \texttt{card\_group} is shared by profiles that normalize to the same name, description and sorted list of service endpoints. We call this a \emph{profile template}. The field \texttt{host\_groups} lists keys for the hosts of the profile file and of the declared endpoints. These keys let us follow a profile link over time and link listings to each other without reading any registrant text.

\subsection{Definitions and counting units}
Table~\ref{tab:flags} lists the flags we use. A \emph{claim} is a listing with a valid profile that declares at least one agent protocol ($B=1$ and $C=1$). A claim is \emph{live} when at least one declared probeable endpoint answered with HTTP 2xx within 10 seconds ($D'=1$). A claim is \emph{agent-like} when such an answer also had the structure of an agent card, a tool list or a protocol object ($E'=1$). The probeable set excludes documentation and code-hosting hosts and endpoint templates with unfilled placeholders. In the deposit's notation these are strata S0mc, S8mc and S9mc. We count listings unless we say otherwise. We count owners as distinct addresses across networks, which gives 273,734 owners at mc\_t2. The deposit's own summaries count network--owner pairs (276,136).

\begin{table}[!htbp]
\centering
\caption{Flags and outcomes used in the paper}\label{tab:flags}
\small
\begin{tabularx}{\linewidth}{lX}
\toprule
Flag & Equals 1 when \\
\midrule
$A$ & the token has a non-empty \texttt{tokenURI} \\
$B$ & the URI resolves to a JSON registration file whose type marks it as ERC-8004 and that has a name \\
$C$ & the file declares at least one agent protocol: MCP, A2A or OASF \\
$D'$ & at least one probeable declared endpoint answers with HTTP 2xx within 10 seconds \\
$E'$ & among live answers, at least one has an agent-like body (agent card, tools, skills, capabilities or MCP/A2A structures) \\
\midrule
Claim & $B=1$ and $C=1$ (deposit stratum S0mc) \\
Live claim & claim and $D'=1$ (S8mc) \\
Agent-like claim & claim and $E'=1$ (S9mc) \\
\bottomrule
\end{tabularx}
\end{table}

\subsection{Quality of the labels}\label{sec:labels}
Liveness is a mechanical probe result. The agent-like flag depends on a heuristic, and the deposit includes a human check of it. The deposit's coders labeled a stratified sample of 300 live endpoints from mc\_t2 under a rubric fixed before that snapshot. One hundred endpoints were coded twice, blind, and disagreements were resolved by consensus. Of the 150 endpoints that the heuristic flagged as agent-like, 107 were judged agent-like and 43 were not. Of the 43 false positives, 42 sat on a single host. Of the 150 live endpoints that the heuristic did not flag, 149 were judged not agent-like. The agent-like label therefore has false positives, and they cluster on one host. We report results for both labels and treat liveness as the cleaner outcome.

\subsection{From listings to sellers}\label{sec:sellers}
A seller can spread its listings over many addresses. One group in our data holds 14,464 claims spread over 13,143 owner addresses. Owner addresses alone therefore miss most of the structure. A seller that runs many listings must still reuse something: a profile link, a profile template or a server. We use this to build \emph{seller groups}, which we also call operators.

We build the groups among protocol claims in two steps. First, we link two claims when they share an owner address, a \texttt{tokenURI} (\texttt{uri\_group}) or a profile template (\texttt{card\_group}), and take connected components with union--find. Second, we merge components whose claims share a primary host, defined as the first host key listed for the claim. We use only the primary host because merging on every listed host would join unrelated sellers through shared infrastructure. The deposit itself offers a related operator view, which counts distinct pairs of network and primary host among agent-like listings (261 at mc\_t2) \citep{kadochnikov2026}. Our groups extend that idea with owner, URI and template links and cover all claims. The procedure yields 819 seller groups at mc\_t2 and 1,085 at mc\_t1. The largest group at mc\_t2 holds 14,464 claims, which is 44.4\% of all claims.

The groups are an approximation. Two sellers that copy the same public template, or that share a host name, end up in one group. One seller that uses unrelated owners, templates and hosts ends up in several. Because the release hides the underlying strings, we cannot audit the groups by hand. We return to this in Section~\ref{sec:limitations}.

\subsection{Seller-level features}
For each seller group we compute the features in Table~\ref{tab:features}. All of them are visible to a buyer before contacting any endpoint: they come from the registration file, the token's on-chain record, the mint history and the reputation registry. We sort them into seven families. The families let us ask which kinds of information carry signal about delivery. For the listing-level analysis we use the same families measured on single listings. These include the network, the declared services, the number of hosts and a flag for hosts on a fixed allowlist of platforms. They also include the URI scheme, encoding and size, the number of listings that share the URI or template, and feedback counts. The last group covers mint timing, batch size, owner portfolio size and transfer status.

\begin{table}[!htbp]
\centering
\caption{Seller-level features by family}\label{tab:features}
\small
\begin{tabularx}{\linewidth}{lX}
\toprule
Family & Features (computed over the seller's claims) \\
\midrule
Chain & main network; number of networks \\
Protocol and service declarations & shares of claims declaring MCP, A2A, OASF, web, API and other services; mean number of declared services; mean number of hosts; share with a host on the platform allowlist \\
Payment and wallet & share declaring x402 payment; share declaring an agent-wallet service; share with a custom on-chain wallet \\
Storage of the profile & shares of inline data, HTTPS and IPFS profiles; mean URI length in bytes \\
Template sharing & mean number of listings sharing the URI; mean number of listings sharing the template; distinct URIs per claim \\
Reputation & mean number of feedback clients; mean number of independent clients (outside the deposit's list of high-volume issuers); share with any independent feedback \\
Registration behaviour & log number of claims; owners per claim; mean age in days; span of mint dates; share minted in batches; share transferred after mint; mean listings per owner \\
\bottomrule
\end{tabularx}
\end{table}

\section{Methods}\label{sec:methods}

\subsection{Overview of the machine-learning analysis}\label{sec:ml-overview}
We use machine learning for two jobs that a buyer or a directory faces in this market. The first is \emph{screening}. Before contacting any agent, the buyer wants to rank sellers by how likely they are to deliver a working service. The second is \emph{monitoring}. After a profile has been checked once, a directory wants to know which profile links to check again, because it cannot recheck all of them every day. In both jobs a model learns from cases whose outcome is known. It then gives a score to cases it has not seen. We also use one method without an outcome, $k$-means clustering, to describe types of owners. Table~\ref{tab:mltasks} lists the four tasks with their unit, outcome, inputs, models, testing and output.

\begin{table}[!htbp]
\centering
\caption{The machine-learning tasks at a glance}\label{tab:mltasks}
\footnotesize
\setlength{\tabcolsep}{4pt}
\begin{tabularx}{\linewidth}{>{\raggedright\arraybackslash}p{1.55cm}*{4}{>{\raggedright\arraybackslash}X}}
\toprule
 & Owner types (RQ1) & Listing-level screen (RQ2) & Seller-level screen (RQ2) & Profile monitor (RQ3) \\
\midrule
Question & Which kinds of owners supply listings? & How well can a model rank claims it has not seen? & Can a buyer rank sellers it has never seen by their chance of delivering? & Which verified profile links should a directory recheck first? \\
\addlinespace
One row is & an owner address (273,734) & a protocol claim (32,602) & a seller group (819 at mc\_t2; 1,085 at mc\_t1) & a profile link that passed validation at mc\_t1 (24,740) \\
\addlinespace
Predicted outcome & none (clustering) & live endpoint (yes/no); agent-like endpoint (yes/no) & live seller: at least half of its claims live (yes/no); agent-like seller, defined the same way & the link fails at mc\_t2 (yes/no) \\
\addlinespace
Inputs & 12 features of the owner's listings & 32 features of the claim, all visible before contact & 31 features of the seller's claims in seven families (Table~\ref{tab:features}) & features of the link at mc\_t1: storage scheme, URI length, sharing, networks, age, services, template size \\
\addlinespace
Models & $k$-means ($k=7$) & boosted trees (LightGBM); logistic regression; network delivery rate & boosted trees (LightGBM); logistic regression; network delivery rate; random score & boosted trees; logistic regression; network--scheme rule; random ranking \\
\addlinespace
How tested & stability over five random starts; silhouette & five-fold cross-validation, five repeats; folds formed at random, by owner or by seller & five-fold cross-validation, ten repeats, whole sellers held out; held-out network; repeat on mc\_t1 & five-fold cross-validation, five seeds; folds grouped by template or by seller; held-out Base and BNB Smart Chain \\
\addlinespace
Output & a type for each owner (Table~\ref{tab:typology}) & a score for each claim; PR-AUC under each fold design (Table~\ref{tab:memorization}) & a score for each seller; PR-AUC, precision and recall in the top 20\%; importance of each feature family; scores of the largest sellers & a ranked list of links; failures found when the top 10\% are checked, by type (Table~\ref{tab:budget}) \\
\bottomrule
\end{tabularx}
\end{table}

\paragraph{The models.} Boosted trees combine many small decision trees. Each new tree corrects the errors of the trees before it, so the model can capture thresholds and interactions between features. We use the LightGBM implementation \citep{ke2017} for the screens and the scikit-learn implementation \citep{pedregosa2011} for the monitor. Logistic regression is a linear benchmark. The network delivery rate and the random score are baselines. A model is useful only if it ranks better than these baselines on data it has not seen. We fix all model settings in advance and do not tune them on the test data.

\paragraph{What the models produce.} Each supervised model outputs a score between 0 and 1 for every unit in the test data. A higher score means that the model expects the outcome to be more likely. A score of 0.8 for a seller means that the model ranks this seller as more likely to deliver than a seller with a score of 0.3. We use the scores the way a buyer or a directory would. We sort the units by score and check the top of the list. We then measure how good the list is. Our main measure is the area under the precision--recall curve (PR-AUC). It averages, over all positive units, the share of positives among the units ranked at or above each one. A perfect ranking scores 1. A random ranking scores, on average, the share of positives in the data, which we call the base rate. For the seller screen we also report precision and recall in the top 20\% of the list: how often a checked seller delivers, and what share of all delivering sellers the check finds. For the monitor we report how many failures a check of the top 10\% of links finds.

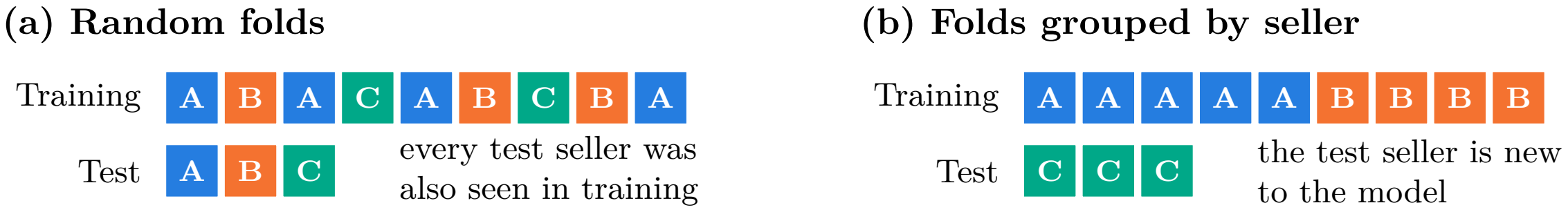
\begin{figure}[!htbp]
\centering
\begin{tikzpicture}[x=1cm,y=1cm,
  cell/.style={minimum width=5.2mm,minimum height=5.2mm,inner sep=0pt,draw=white,line width=0.8pt,text=white,font=\scriptsize\bfseries},
  lab/.style={font=\footnotesize,anchor=east},
  ttl/.style={font=\small\bfseries,anchor=west}]
\definecolor{sA}{HTML}{257DE0}\definecolor{sB}{HTML}{F47230}\definecolor{sC}{HTML}{00A888}
\node[ttl] at (-1.6,1.25) {(a) Random folds};
\node[lab] at (0,0.55) {Training};
\node[lab] at (0,-0.15) {Test};
\foreach \c/\l [count=\i from 0] in {sA/A,sB/B,sA/A,sC/C,sA/A,sB/B,sC/C,sB/B,sA/A}
  \node[cell,fill=\c] at ({0.35+\i*0.56},0.55) {\l};
\foreach \c/\l [count=\i from 0] in {sA/A,sB/B,sC/C}
  \node[cell,fill=\c] at ({0.35+\i*0.56},-0.15) {\l};
\node[font=\footnotesize,anchor=west,align=left] at (2.2,-0.15) {every test seller was\\ also seen in training};
\begin{scope}[xshift=8.2cm]
\node[ttl] at (-1.6,1.25) {(b) Folds grouped by seller};
\node[lab] at (0,0.55) {Training};
\node[lab] at (0,-0.15) {Test};
\foreach \c/\l [count=\i from 0] in {sA/A,sA/A,sA/A,sA/A,sA/A,sB/B,sB/B,sB/B,sB/B}
  \node[cell,fill=\c] at ({0.35+\i*0.56},0.55) {\l};
\foreach \c/\l [count=\i from 0] in {sC/C,sC/C,sC/C}
  \node[cell,fill=\c] at ({0.35+\i*0.56},-0.15) {\l};
\node[font=\footnotesize,anchor=west,align=left] at (2.2,-0.15) {the test seller is new\\ to the model};
\end{scope}
\end{tikzpicture}
\caption{Two ways to form training and test data. Each square is a claim and each letter a seller. With random folds (a), claims of the same seller appear on both sides, so a model can score test claims by recognizing the seller. With folds grouped by seller (b), the model is scored only on sellers it has not seen. The seller-level screen meets this condition by construction, because each seller is a single row.}\label{fig:folds}
\end{figure}

\paragraph{How the models are tested.} A model must be tested on units it did not see during training. We use five-fold cross-validation. We split the data into five parts, train on four and score the fifth, and repeat until every unit has been scored once. How the parts are formed is the central design choice of this paper, and Figure~\ref{fig:folds} illustrates it. With random parts, the claims of one seller fall into both training and test data. The model can then score a test claim correctly by recognizing its seller, without learning anything that would help with a new seller. With parts formed by seller, all claims of a seller sit in the same part, so the model is always tested on sellers it has never seen. This is the situation of a buyer that meets a new seller. We report both designs for the listing-level screen to show the size of the difference. All main results use designs that hold out whole sellers.

\paragraph{Other outputs.} Besides the scores, the analysis produces three outputs that we use to interpret the results. Feature-family ablation and TreeSHAP values show which kinds of information the seller screen relies on. The scores of individual large sellers show where the screen fails. Counts of failures found, by type, show what a monitor can and cannot catch. The rest of this section gives the details of each task.

\subsection{Market structure (RQ1)}
We measure the claim--delivery gap as the share of claims that are live or agent-like, by network and in total, at both snapshots. Entrants are listings present at mc\_t2 and absent at mc\_t1. For concentration we report the share held by the largest unit and the ten largest units, and the Herfindahl--Hirschman index
\begin{equation}
\mathrm{HHI} = 10{,}000 \sum_{i} s_i^2,
\end{equation}
where $s_i$ is the share of unit $i$. We compute it over owners, primary hosts and seller groups.

To describe who supplies listings, we cluster all 273,734 owners with $k$-means. Each owner is described by twelve features: number of listings, number of networks, span of mint dates, share minted in batches, share with a URI, share with an inline data URI, distinct URIs per listing, share transferred, share with a custom wallet, share using a template shared by at least 100 owners, share that claims a protocol, and mean feedback clients. We apply $\log(1+x)$ and standardize. Delivery outcomes are not inputs. We choose $k$ between 3 and 8 by stability first, measured as the mean adjusted Rand index between solutions from five random starts, and then by the silhouette score on a random sample of 20,000 owners. This selects $k=7$ (mean adjusted Rand index 0.9997, silhouette 0.650).

\subsection{Screening (RQ2)}\label{sec:methods-screen}
We frame screening as a prediction problem \citep{kleinberg2015}. A buyer sees the features before it contacts an endpoint, and delivery is the outcome it wants to predict. A good screen ranks working sellers above the rest. We run the analysis at two levels. The listing-level screen shows how much the fold design matters. The seller-level screen gives our main results.

\paragraph{Listing level.} The unit is one of the 32,602 claims at mc\_t2. The targets are live and agent-like. The inputs are 32 features of the claim, grouped into the same seven families as in Table~\ref{tab:features}. We compare three ways to form five cross-validation folds: random folds, folds grouped by owner address, and folds grouped by seller group. Grouped folds keep all claims of a group in the same fold \citep{roberts2017}. We fit LightGBM \citep{ke2017} with fixed settings (300 trees, learning rate 0.05, 31 leaves, at least 50 claims per leaf, row and column subsampling of 0.8). We compare it with an L2-penalized logistic regression on log-transformed and standardized features and with the network's training-set delivery rate. We repeat each scheme five times with different fold seeds.

\paragraph{Seller level.} The unit is one seller group. A seller is live when at least half of its claims are live, and agent-like when at least half are agent-like. At mc\_t2, 246 of 819 sellers are live (30.0\%) and 155 are agent-like (18.9\%). The inputs are the 31 features in Table~\ref{tab:features}. Each seller is one row, so ordinary stratified five-fold cross-validation already holds out whole sellers. We repeat it ten times with different seeds. We compare four scores: a random score; the smoothed delivery rate of the seller's main network,
\begin{equation}
\hat p_{c} = \frac{f_c + 5\bar p}{n_c + 5},
\end{equation}
where $f_c$ of $n_c$ training sellers on network $c$ deliver and $\bar p$ is the training rate; an L2-penalized logistic regression; and LightGBM with fixed settings (200 trees, learning rate 0.05, 15 leaves, at least 10 sellers per leaf, row and column subsampling of 0.8). We did not tune any settings on the evaluation data.

We report the area under the precision--recall curve (PR-AUC), computed as average precision. This measure suits rare positives \citep{saito2015}. We also report the ROC-AUC. We also report precision and recall when a buyer checks the top-ranked 20\% of sellers. Because sellers differ greatly in size, we also report a claim-weighted PR-AUC in which each seller counts in proportion to its number of claims.

To see which information matters, we run two ablations for each feature family: a model that uses only that family, and a model that uses all families except that one. We also compute TreeSHAP values \citep{lundberg2020} from a model fitted to all sellers and report the mean absolute contribution of each family to the log-odds. We test transfer across networks by training on sellers from all other main networks and testing on sellers from Base, Ethereum, BNB Smart Chain or Celo in turn. We replicate the main models on the 1,085 seller groups at mc\_t1. Finally, we average each seller's out-of-fold score over the ten repetitions to see how the screen treats the largest sellers.

\subsection{Monitoring (RQ3)}\label{sec:methods-monitor}
The monitoring cohort starts from listings at mc\_t1 whose profile was fetched from an external location and passed validation ($B=1$ and status \texttt{resolved}). Inline data profiles need no fetch and are excluded. The unit is a distinct profile link (\texttt{uri\_group}). We keep links whose \texttt{tokenURI} is byte-identical at mc\_t2. At mc\_t2 each link has one of four outcomes: usable (still passes validation), invalid profile (a JSON object is returned but fails validation), no JSON object, or fetch failure. All registrations that share a link have the same outcome, which we checked.

The features come from mc\_t1: URI scheme, URI length in bytes, number of registrations sharing the link, membership in each network, number of networks, age of the oldest registration in days, declared service types, and the number of mc\_t1 listings that share the profile template. The positive class is any failure. We compare a random ranking; a rule that ranks links by the smoothed failure rate of their combination of networks and URI scheme in training, $(f + 10\bar p)/(n + 10)$, with the scheme rate as a fallback; an L2-penalized logistic regression; and histogram gradient boosting with 100 iterations \citep{pedregosa2011}. In each test fold the monitor checks the top-ranked 10\% of links, and we count the failures found, by type.

The key design choice is how to group links into folds. We use two groupings. The first groups links by profile template, which keeps exact copies of a template together. The second groups links by seller, using connected components over template, owner and primary host. We run five-fold stratified grouped cross-validation with five seeds under each grouping. We also hold out whole networks. For Base and for BNB Smart Chain, we train on links that are not on the held-out network and share no group with it, and test on all links on that network. As a check we add seven seller-level features to the monitor: owners per link, feedback clients, independent clients, custom-wallet share, listings per owner, batch size and transfer share.

\section{Results}\label{sec:results}

\subsection{Claims, delivery and entry (RQ1)}\label{sec:rq1}

At mc\_t2, 349,688 of 401,149 listings (87.2\%) carry a \texttt{tokenURI}, and 223,237 (55.6\%) resolve to a valid registration file. Most valid files declare no agent protocol. Only 32,602 listings (8.1\%) claim one. Of these claims, 6,667 (20.4\%) expose a live endpoint and 5,990 (18.4\%) answer with an agent-like body. The first snapshot gives similar shares: 21.4\% and 18.2\% of 26,521 claims.

\begin{figure}[!htbp]
\centering
\includegraphics[width=\linewidth]{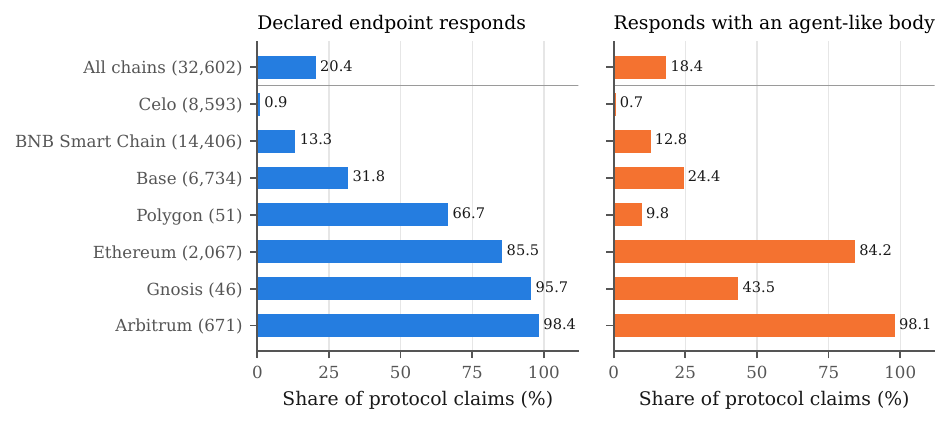}
\caption{Share of protocol claims that deliver, by network, at mc\_t2. Left: claims with a live endpoint. Right: claims whose endpoint answers like an agent. Networks with at least 40 claims; the number of claims is in parentheses.}\label{fig:gap}
\end{figure}

Figure~\ref{fig:gap} shows that the gap differs sharply across networks. On Arbitrum and Ethereum most claims deliver. On BNB Smart Chain, which holds 44.2\% of all claims, 13.3\% of claims are live. On Celo, 80 of 8,593 claims are live (0.9\%). Gnosis and Polygon show another pattern. Most of their endpoints respond, but far fewer of the responses look like an agent.

\paragraph{Entry.} Between the two snapshots 10,279 listings entered. Of these, 6,011 (58.5\%) claimed a protocol, against 6.8\% of the 390,870 listings that already existed. Only 430 of the entrant claims (7.2\%) were live, against 23.5\% of the claims of existing listings. Entry was concentrated on BNB Smart Chain (7,106 entrants, 69.1\%) and Base (2,519, 24.5\%). Of the 430 entrant claims that were live, only 2 used a primary host that did not appear among the hosts of the first snapshot. Over six days, entry added many claims and almost no new working infrastructure. Existing listings were stable. Only 84 of 390,870 changed their \texttt{tokenURI}. Of the 4,818 agent-like listings at mc\_t1, 4,602 (95.5\%) were still agent-like at mc\_t2. Another 959 became agent-like, 938 of them on two hosts.

\paragraph{Mass templates.} Half of all listings come from a handful of templates. Nine profile templates are each used by at least 100 owners. Together they account for 202,457 listings (50.5\%) held by 186,021 owners. Only 830 of these listings claim a protocol. All 830 use one template on one host on BNB Smart Chain, and all of them answer like an agent. The largest template alone covers 114,973 listings held by 112,725 owners, and all of them point to one \texttt{tokenURI}. The pattern of many one-off owners minting the same file resembles the airdrop farming seen in token markets \citep{halaburda2024,zhou2024}. We cannot observe motives, so we only describe the pattern.

\paragraph{Who supplies listings.} Table~\ref{tab:typology} shows the seven owner types from the clustering. Three types hold 238,464 owners (87.1\%) and 266,010 listings (66.3\%), but only 25 claims. They are one-off listings that come mostly from mass templates, and owners that set a wallet but no profile link. Supply of claims comes from two types. Small holders that claim a protocol supply 19,078 claims (58.5\% of all claims), but only 13.6\% of these answer like an agent. A small type of 315 batch minters supplies 2,013 claims, and 94.1\% of them answer like an agent. These 315 owners supply 1,895 agent-like listings, which is 31.6\% of the total.

\begin{table}[!htbp]
\centering
\caption{Owner types from $k$-means clustering at mc\_t2}\label{tab:typology}
\footnotesize
\setlength{\tabcolsep}{3.5pt}
\begin{tabular}{>{\raggedright\arraybackslash}p{4.2cm}rrrrrrrr}
\toprule
 & & & Median & Batch & Claims & & Agent- & Agent-like \\
Type & Owners & Listings & listings & (\%) & (\% listings) & Claims & like & (\% claims) \\
\midrule
\input{tables/tab_typology.tex} 
\bottomrule
\end{tabular}
\tnote{Clusters from $k$-means on twelve owner-level features ($k=7$). Delivery is not an input. Batch is the mean share of an owner's listings minted in multi-mint transactions. The agent-like share is shown for types with at least 50 claims.}
\end{table}

\paragraph{Concentration.} Table~\ref{tab:concentration} measures concentration three ways. By owner address, the ten largest owners hold 34.6\% of claims. By primary host, the ten largest hosts hold 90.5\% of claims and 89.4\% of agent-like listings. By seller group, the ten largest groups hold 94.3\% of claims and 93.5\% of agent-like listings, with an HHI of 2,800 for claims. Owner counts understate concentration because large sellers spread over many addresses. Concentration extends to infrastructure. The deposit's aggregate network pass finds 3,147 live agent-like endpoints at mc\_t2 on 214 hosts. Vercel serves 75.2\% of these endpoints and Cloudflare 19.0\%, and the provider-level HHI is 6,019. Working endpoints also persist. Of the endpoints live at mc\_t2, 97.2\% were still live 47 days later, and 96.1\% of agent-like endpoints still answered like an agent.

\begin{table}[!htbp]
\centering
\caption{Concentration of listings, claims and delivery at mc\_t2}\label{tab:concentration}
\footnotesize
\setlength{\tabcolsep}{3.5pt}
\begin{tabular}{lrrrrrrrrr}
\toprule
 & \multicolumn{3}{c}{Owner address} & \multicolumn{3}{c}{Primary host} & \multicolumn{3}{c}{Seller group} \\
\cmidrule(lr){2-4}\cmidrule(lr){5-7}\cmidrule(lr){8-10}
Set & Units & Top 10 (\%) & HHI & Units & Top 10 (\%) & HHI & Units & Top 10 (\%) & HHI \\
\midrule
\input{tables/tab_concentration.tex} 
\bottomrule
\end{tabular}
\tnote{Shares are over listings in each set that have the unit; 162,442 listings have a host. Seller groups are defined among claims only. For the live and agent-like rows, a seller group's weight is its number of live or agent-like claims.}
\end{table}

\subsection{Screening (RQ2)}\label{sec:rq2}

The screens in this section give a score to each claim or seller (Section~\ref{sec:ml-overview}). We judge them by how well these scores rank delivering claims or sellers above the rest.

\paragraph{Delivery belongs to sellers.} Of the 819 seller groups at mc\_t2, 646 hold a single claim. Among the 173 groups with more than one claim, 140 (80.9\%) are pure on liveness: either all of their claims are live or none is. For agent-like responses the figure is 150 (86.7\%). Weighted by claims, the majority outcome of a claim's group matches the claim's own outcome for 95.3\% of claims on liveness and 95.7\% on agent-like responses. The largest groups illustrate the pattern. The largest, on BNB Smart Chain, holds 14,464 claims from 13,143 owner addresses. Almost all of them use HTTPS profiles, and only two are live. The second, on Celo, holds 8,487 inline-data claims from two addresses, none live. The fourth, on Base, holds 2,150 IPFS-hosted claims, all of them agent-like. The fifth, on BNB Smart Chain, holds 831 claims from 822 addresses, all agent-like.

\paragraph{Listing-level screens memorize sellers.} Table~\ref{tab:memorization} shows what happens when the same classifier is evaluated in three ways. With random folds, boosted trees reach a PR-AUC of 0.998 for liveness and 0.999 for agent-like responses. Grouping folds by owner address changes little (0.993 and 0.976), because the large sellers use many addresses. Grouping folds by seller changes everything. PR-AUC falls to 0.518 for liveness and 0.258 for agent-like responses. For agent-like responses the boosted model falls below the network delivery rate (0.333). The near-perfect scores came from recognizing sellers that also appear in the training folds. A directory that evaluated its ranking this way would believe it can screen sellers it has never seen. The seller-grouped results show that it cannot.

\begin{table}[!htbp]
\centering
\caption{Listing-level screens of 32,602 claims under three fold designs}\label{tab:memorization}
\footnotesize
\setlength{\tabcolsep}{4pt}
\begin{tabular}{lrrrrrr}
\toprule
 & \multicolumn{3}{c}{Live endpoint} & \multicolumn{3}{c}{Agent-like endpoint} \\
\cmidrule(lr){2-4}\cmidrule(lr){5-7}
Fold design and model & PR-AUC & ROC-AUC & Prec.\ 10\% & PR-AUC & ROC-AUC & Prec.\ 10\% \\
\midrule
\input{tables/tab_memorization.tex} 
\bottomrule
\end{tabular}
\tnote{Means over five repetitions of five-fold cross-validation. Precision is measured when the top-ranked 10\% of claims in each test fold are checked. Operator-grouped folds hold out whole seller groups.}
\end{table}

\paragraph{Seller-level screens.} Table~\ref{tab:opmodels} reports the screens built with one row per seller. The output of each screen is a ranked list of the 819 sellers, and the table summarizes how good that list is. Boosted trees reach a PR-AUC of 0.738 for live sellers, against 0.311 for a random score, 0.400 for the network rate and 0.671 for logistic regression. A buyer that checks the top-ranked 20\% of sellers finds a live seller 78.9\% of the time and finds 52.6\% of all live sellers. For agent-like sellers the boosted PR-AUC is 0.714, against 0.197 for a random score. The results replicate on the 1,085 seller groups at mc\_t1, with PR-AUC values of 0.773 and 0.765.

The claim-weighted column tells a different story. Weighted by claims, the boosted screen reaches a PR-AUC of 0.241 for liveness, below the 0.444 of a random score. The random score has a large standard deviation in this column because a few sellers carry most of the weight. The screen ranks most sellers well but ranks the sellers that hold most claims badly. We examine these sellers below.

\begin{table}[!htbp]
\centering
\caption{Seller-level screens}\label{tab:opmodels}
\small
\begin{tabular}{lrrrrrr}
\toprule
 & & & & Precision & Recall & Claim-weighted \\
 & PR-AUC & SD & ROC-AUC & top 20\% & top 20\% & PR-AUC \\
\midrule
\input{tables/tab_operator_models.tex} 
\bottomrule
\end{tabular}
\tnote{Means and standard deviations over ten repetitions of stratified five-fold cross-validation with one row per seller group, so every test fold holds out whole sellers. Base rates at mc\_t2 are 0.300 (live) and 0.189 (agent-like); at mc\_t1 they are 0.257 and 0.153. The claim-weighted PR-AUC weights each seller by its number of claims.}
\end{table}

\begin{figure}[!htbp]
\centering
\includegraphics[width=\linewidth]{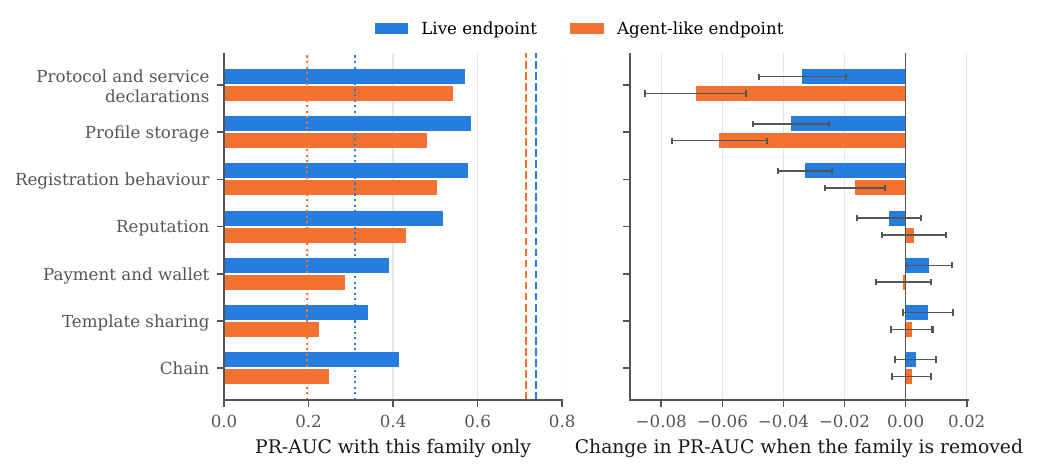}
\caption{Seller-level ablation by feature family. Left: PR-AUC of boosted trees that use only one family. Dashed lines mark the model with all families and dotted lines the random score, in the color of each target. Right: change in PR-AUC when one family is removed from the full model, with one standard deviation across ten repetitions.}\label{fig:ablation}
\end{figure}

\paragraph{Which signals carry information.} Figure~\ref{fig:ablation} reports the two ablations. Three families carry the signal: protocol and service declarations, storage of the profile, and registration behaviour. Used alone, each reaches a PR-AUC between 0.569 and 0.584 for live sellers. Removing any one of them lowers the PR-AUC of the full model by 0.033 to 0.038 for live sellers. For agent-like sellers, removing declarations costs 0.069 and removing storage costs 0.061. The other four families add nothing once these three are present. Removing reputation changes the PR-AUC by $-0.005$ for live sellers and $+0.003$ for agent-like sellers. Removing payment and wallet fields changes it by $+0.008$ and $-0.001$. Template sharing and network change it by less than 0.008 either way.

Reputation is not empty. Used alone it reaches a PR-AUC of 0.519 for live sellers, well above the base rate. But its information overlaps with the age and registration history of the seller. TreeSHAP agrees with this reading. The families with the largest mean absolute contribution are declarations (1.50 on the log-odds scale for live sellers and 2.29 for agent-like sellers), registration behaviour (1.42 and 1.34) and storage (0.81 and 1.08). Reputation follows at 0.55 and 0.64, and network, payment and template sharing each contribute less than 0.13. The single most important feature for agent-like sellers is the share of claims that declare A2A (1.24). For live sellers it is the mean age of the seller's listings (0.69).

\paragraph{Claim-level patterns mislead.} Simple tabulations at the listing level point in the wrong direction for several signals. Table~\ref{tab:signals} compares delivery rates computed over claims with rates computed over sellers. Of claims stored on IPFS, 89.6\% are live, against 11.9\% of other claims. Yet only 23.1\% of sellers that use IPFS are live, against 32.7\% of other sellers. The reason is composition. One seller with 2,150 IPFS claims, all live, dominates the claim count. HTTPS shows the reverse. Only 14.9\% of HTTPS claims are live, but 80.2\% of HTTPS sellers are. Here the 14,464 dead claims of the largest seller dominate. A2A and OASF declarations, agent-wallet services, custom wallets and independent feedback all look like negative signals over claims and positive signals over sellers. An analyst who judged a signal from listing counts would draw the wrong conclusion for seven of the ten signals in the table.

\begin{table}[!htbp]
\centering
\caption{Delivery rates by signal, over claims and over sellers}\label{tab:signals}
\small
\begin{tabular}{lrrrrrr}
\toprule
 & \multicolumn{3}{c}{Claims} & \multicolumn{3}{c}{Seller groups} \\
\cmidrule(lr){2-4}\cmidrule(lr){5-7}
 & & \multicolumn{2}{c}{Live (\%)} & & \multicolumn{2}{c}{Live sellers (\%)} \\
\cmidrule(lr){3-4}\cmidrule(lr){6-7}
Signal & Number & With & Without & Number & With & Without \\
\midrule
\input{tables/tab_signals.tex} 
\bottomrule
\end{tabular}
\tnote{At mc\_t2. A seller group has a signal when any of its claims has it. A live seller has at least half of its claims live.}
\end{table}

\paragraph{Transfer across networks and time.} Table~\ref{tab:loco} trains the seller-level model on all other main networks and tests it on one. The screen transfers to every network. Its PR-AUC exceeds the base rate of the held-out network in all eight cases. The gains are smaller than in pooled cross-validation. On Base, which holds 615 of the 819 sellers, the PR-AUC for live sellers is 0.515 against a base rate of 0.247. The replication on mc\_t1 in Table~\ref{tab:opmodels} shows that the result does not depend on one snapshot.

\begin{table}[!htbp]
\centering
\caption{Seller-level screens tested on a held-out main network}\label{tab:loco}
\small
\begin{tabular}{lrrrrrrr}
\toprule
 & & \multicolumn{3}{c}{Live seller} & \multicolumn{3}{c}{Agent-like seller} \\
\cmidrule(lr){3-5}\cmidrule(lr){6-8}
Held-out network & Sellers & Positive & Base rate & PR-AUC & Positive & Base rate & PR-AUC \\
\midrule
\input{tables/tab_loco.tex} 
\bottomrule
\end{tabular}
\tnote{Boosted trees trained on sellers whose main network is any other network and tested on all sellers of the held-out network, at mc\_t2.}
\end{table}

\begin{figure}[!htbp]
\centering
\includegraphics[width=0.86\linewidth]{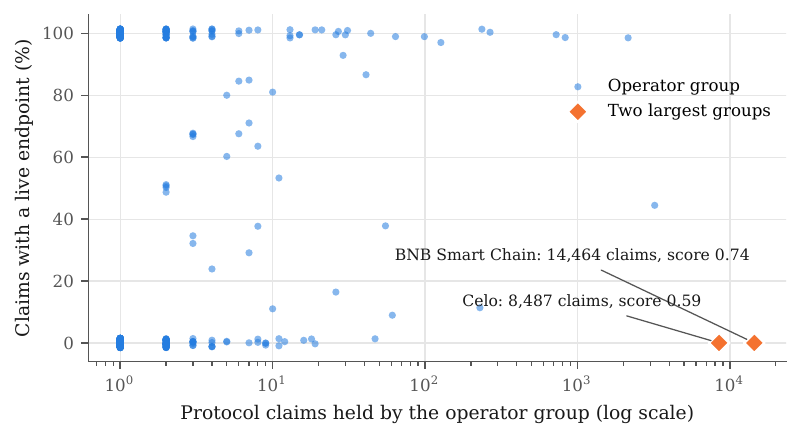}
\caption{Seller size and delivery at mc\_t2. Each point is a seller group. Points are jittered vertically by up to 1.5 percentage points. The two largest groups are labeled with their mean out-of-fold score from the live screen, averaged over ten repetitions.}\label{fig:giants}
\end{figure}

\paragraph{The largest sellers defeat the screen.} Figure~\ref{fig:giants} plots each seller's size against its share of live claims. Most sellers sit at 0\% or 100\%. The two largest sellers sit at or near zero, and together they hold 70.4\% of all claims. Their mean out-of-fold scores for liveness are 0.74 (BNB Smart Chain, 14,464 claims) and 0.59 (Celo, 8,487 claims). Both are above 0.5. Their profiles look, to the model, like those of sellers that deliver. At a cut-off of 0.5, the live screen classifies 80.8\% of sellers correctly but only 14.8\% of claims. Computed on these averaged scores, the claim-weighted PR-AUC is 0.249 with all sellers and 0.783 without the two largest. The agent-like screen scores the two sellers lower (0.41 and 0.21) and classifies 85.5\% of claims correctly at the same cut-off. Its errors fall on large sellers that do deliver. The fourth-largest seller, whose 2,150 claims are all agent-like, receives a mean score of 0.03.

\subsection{Monitoring (RQ3)}\label{sec:rq3}

\paragraph{Verified profiles fail behind unchanged links.} At mc\_t1, 26,320 registrations with 24,795 distinct external profile links passed validation. At mc\_t2, 26,265 registrations and 24,740 links still carried the same \texttt{tokenURI}. Table~\ref{tab:outcomes} shows their outcomes. Six days later, 3,443 links (13.9\%) no longer yielded a usable profile. Of these, 1,127 failed to fetch, 1,951 returned a JSON object that failed validation, and 365 returned no JSON object. Failures differ by storage. Every invalid profile and every response without JSON came from an HTTPS link. IPFS links never returned changed content, but 995 of 3,702 (26.9\%) failed to fetch. Failures also cluster by network. Of the 1,951 invalid profiles, 1,833 belong to links on BNB Smart Chain, and all 365 responses without JSON come from Celo.

\begin{table}[!htbp]
\centering
\caption{Outcomes at mc\_t2 of profile links that passed validation at mc\_t1}\label{tab:outcomes}
\small
\begin{tabular}{lrrrrrr}
\toprule
URI scheme & Links & Usable & Fetch failure & Invalid profile & No JSON object & Failed (\%) \\
\midrule
\input{tables/tab_outcomes.tex} 
\bottomrule
\end{tabular}
\tnote{Links whose \texttt{tokenURI} is byte-identical at both snapshots. The last row counts registrations; all registrations that share a link have the same outcome.}
\end{table}

\paragraph{Failures cluster in sellers.} Grouping the 24,740 links by seller gives 874 groups. Template grouping gives 24,324 groups, because almost every link has its own template. The two groupings describe the failures very differently. Under template grouping, the 1,951 invalid profiles are spread over 1,851 groups. Under seller grouping, they fall into six groups, and one group on BNB Smart Chain holds 1,730 of them (88.7\%). In that group 72.3\% of all 2,393 links failed at once. The 365 responses without JSON fall into three seller groups on Celo. Fetch failures are more diffuse: they appear in 473 seller groups, and the largest holds 7.3\% of them.

\begin{figure}[!htbp]
\centering
\includegraphics[width=\linewidth]{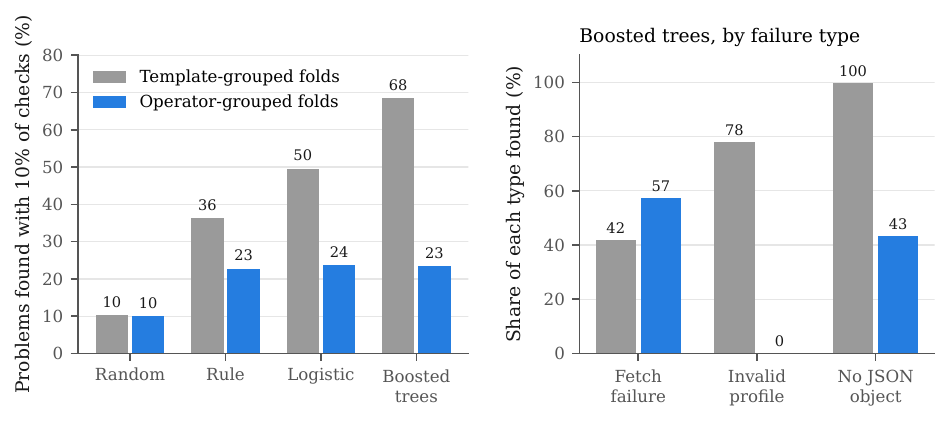}
\caption{Budgeted monitoring under two fold designs. Left: share of all failures found when each test fold's top 10\% of links are checked. ``Rule'' ranks links by the smoothed failure rate of their network and URI scheme. Right: share of each failure type found by boosted trees. Means over five seeds.}\label{fig:budget}
\end{figure}

\paragraph{Budgeted monitoring.} Each monitor outputs a ranked list of links. Table~\ref{tab:budget} and Figure~\ref{fig:budget} report what a monitor finds when it checks the top 10\% of that list. Under template grouping, boosted trees find 2,355.8 failures on average (68.4\%), logistic regression 49.5\% and the network--scheme rule 36.2\%. These numbers suggest that a learned monitor nearly doubles the yield of a rule. Under seller grouping the advantage almost disappears. Boosted trees find 806.8 failures (23.4\%), logistic regression 23.6\% and the rule 22.7\%. A random ranking finds about 10\% under both groupings, as it should.

The breakdown by type explains the collapse. Under template grouping the boosted monitor finds 77.9\% of invalid profiles. Under seller grouping it finds 0.2\%. The invalid profiles come almost entirely from one seller. When that seller is in the test fold, nothing like it remains in training. The monitor learned that seller, not a general pattern of content failure. Fetch failures behave differently. They are spread over many sellers, and here the learned monitor does add value under seller grouping: boosted trees find 57.2\% of fetch failures, against 37.0\% for the rule and 9.7\% for a random ranking. The rule finds every response without JSON under both groupings, because these sit in one network and scheme.

The network holdouts point the same way. On held-out Base, where most failures are fetch failures, boosted trees find 28.7\% of failures under seller grouping and the rule 1.1\%. On held-out BNB Smart Chain, where most failures are invalid profiles, boosted trees find 13.5\% and a random ranking 9.9\%. Adding the seven seller-level features to the monitor raises the boosted result under seller grouping only to 864.0 failures (25.1\%).

\begin{table}[!htbp]
\centering
\caption{Failures found by a monitor that checks 10\% of links}\label{tab:budget}
\small
\begin{tabular}{lrrrrrrr}
\toprule
 & \multicolumn{5}{c}{Grouped cross-validation} & \multicolumn{2}{c}{Held-out network} \\
\cmidrule(lr){2-6}\cmidrule(lr){7-8}
 & Failures & \multicolumn{4}{c}{Share found (\%)} & Base & BNB \\
\cmidrule(lr){3-6}
Model & found & Any & Fetch & Invalid & No JSON & any (\%) & any (\%) \\
\midrule
\input{tables/tab_budget.tex} 
\bottomrule
\end{tabular}
\tnote{Means over five seeds. In cross-validation the monitor checks the top-ranked 10\% of each test fold: 2,477 links under template grouping and 2,475 under seller grouping, out of 24,740. The totals are 3,443 failures, 1,127 fetch failures, 1,951 invalid profiles and 365 responses without JSON. The held-out Base set has 829 failures among 6,168 links and the held-out BNB Smart Chain set 1,929 among 12,546.}
\end{table}

\section{Discussion}\label{sec:discussion}

\paragraph{The seller is the unit of quality.} Our central finding is that delivery in this market is a property of sellers. Claims within a seller group almost always share the same outcome, and a few groups hold most claims. The registry, however, records listings. This mismatch has three consequences. First, listing counts overstate the size of the market. The 32,602 claims at mc\_t2 come from 819 seller groups, and ten of these hold 94.3\% of claims. Second, any statistic computed over listings is a statistic about a few large sellers. Our signal table shows how this can reverse the apparent value of IPFS storage, A2A declarations and feedback. Third, any evaluation of a screen that lets one seller's listings fall on both sides of the split will overstate what the screen can do. The drop from 0.998 to 0.518 in Table~\ref{tab:memorization} shows the size of the effect. The same caution applies to research that predicts outcomes for tokens, addresses or listings in other blockchain markets.

\paragraph{Cheap disclosures carry some information.} The profile is a voluntary disclosure that costs almost nothing to write. One might expect it to carry no information. It does carry some. What a seller declares, where it stores the profile and how it registered together rank typical sellers well. This fits evidence from other online and token markets that voluntary disclosure carries information about quality \citep{lewis2011,howell2020,fisch2019}. The limit appears at the top of the size distribution. The two largest sellers hold 70.4\% of claims, deliver almost nothing, and still receive high scores from the live screen. Their profiles resemble those of sellers that deliver. We do not observe intent. The economic point does not depend on intent. When the features that separate sellers are cheap to produce, a seller that produces them at scale can pool with working sellers \citep{akerlof1970,spence1973}. A screen trained on many small sellers then fails exactly where most listings sit.

\paragraph{Feedback adds little at this stage.} Reputation systems are the standard answer to hidden quality on platforms \citep{dellarocas2003,tadelis2016}. In our data the feedback recorded in the ERC-8004 reputation registry adds nothing to the seller screen once declarations, storage and registration history are known. The data cannot tell us why. One reading is that the information in feedback overlaps with what registration history already shows. Used alone, feedback ranks sellers well above chance, but removing it from the full model costs nothing. Another reading is that feedback is cheap to produce in a registry where identities are cheap, a concern familiar from review platforms \citep{luca2016,mayzlin2014}. Either way, buyers who rely on feedback counts gain nothing beyond what the profile shows.

\paragraph{Monitoring must follow the seller.} Profiles that passed validation do not stay usable, even when the on-chain link stays the same. The two main failure types behave differently and call for different responses. Content failures, where a link returns JSON that no longer validates, occur only on HTTPS links in our cohort. They come in bursts from single sellers: in one seller group, 72.3\% of links failed together. A monitor that learns from other sellers cannot anticipate such a burst. A rule that rechecks the remaining links of a seller once one of them fails would follow the structure we observe, though our two snapshots do not let us test its timing. Fetch failures are spread across many sellers. For these a learned monitor finds clearly more than a rule. IPFS links show the trade-off between the two failure types. No IPFS link in our cohort returned invalid content, as content addressing implies. More than a quarter of IPFS links, however, failed to fetch.

\paragraph{Implications for protocol design.} The results suggest three changes to registries of this kind. First, registries and directories should treat sellers as the unit of trust. A way for a seller to attest that a set of listings belongs to it, with feedback and validation attached to that set, would match the structure of quality we observe. It would also make it harder to escape a bad record by minting new identities. Second, registration files should carry a content commitment. A hash of the profile stored on-chain, or content-addressed storage with a pinning commitment, would let any buyer detect the content failures that make up more than half of the failures we observe. Third, evidence of delivery should come from outside the profile. The ERC-8004 validation registry provides a place for such evidence. Our data do not cover it, but our results show why declarations alone cannot serve as evidence of delivery.

\section{Limitations}\label{sec:limitations}

Our study has limits that follow from the data. First, the data contain no prices, payments or usage. We can measure claims and delivery, but not demand, transaction volume or welfare. Second, the two snapshots are six days apart. Entry, transitions and profile failures are measured over this short window. The 47-day endpoint persistence we cite comes from aggregate results in the deposit and cannot be linked to listings. Third, the release hides all URLs, hosts and profile text. This protects registrants, but it means our seller groups rest on shared keys that we cannot inspect. Groups may merge sellers that copy a public template or share a host name, and may split sellers that keep their infrastructure separate. Fourth, the agent-like label has false positives that cluster on one host (Section~\ref{sec:labels}). Liveness rests on probes at one point in time.

Fifth, our results describe associations. They do not identify the causal effect of any signal on delivery. We attempted double machine learning estimates \citep{chernozhukov2018} for individual signals with seller-grouped cross-fitting. Depending on the signal, the estimated propensity scores fell inside $(0.01, 0.99)$ for only 0.3\% to 54\% of claims. Several point estimates also fell outside the unit interval. We therefore report no causal estimates. Sixth, the screens and monitors use fixed settings and simple baselines. Other models may do better. Our main comparisons concern how the same model behaves under different evaluation designs. These comparisons do not depend on the choice of model.

\section{Conclusion}\label{sec:conclusion}

ERC-8004 gives AI agents a public and permissionless place to register. We used two complete snapshots of this registry on 13 networks to ask whether buyers can tell which agents work. Only 8.1\% of listings claim an agent protocol, and only one claim in five exposes a working endpoint. Quality is a property of sellers, and a few sellers hold most claims. Screens that work at the listing level mostly recognize sellers they have already seen. Screens built at the seller level do carry information. It comes from what sellers declare, where they store profiles and how they register, and not from feedback or payment fields. These screens fail on the two largest sellers, which deliver almost nothing and look like sellers that do. Profiles that pass validation can fail within days behind an unchanged on-chain link, and the largest share of such failures comes from single sellers that change their content at once. Markets for AI agents will need trust mechanisms that operate at the level of sellers, commitments that bind the content behind a link, and evaluation practices that hold out whole sellers.

\section*{Data and code availability}
The data are public: ERC8004-MN v2.0.0, \url{https://doi.org/10.5281/zenodo.22047444}, released under CC0 1.0 \citep{kadochnikov2026}.

The analysis code is available at
\begin{center}
\url{https://github.com/rischanlab/screening-monitoring-ai-agents-erc8004}
\end{center}
It downloads the deposit and verifies it against the published checksums, runs every analysis reported in this paper, and checks a new run against reference checksums. The analysis uses Python with pandas, scikit-learn \citep{pedregosa2011} and LightGBM \citep{ke2017}.

\bibliographystyle{plainnat}
\bibliography{references}

\end{document}

%% file: tables/tab_market.tex
BNB Smart Chain & 268,682 & 179,227 & 14,406 & 13.3 & 12.8 & $3.2\times10^{-5}$ BNB & 574 \\
Base & 63,774 & 17,750 & 6,734 & 31.8 & 24.4 & $1.1\times10^{-6}$ ETH & 395 \\
Ethereum & 50,043 & 11,555 & 2,067 & 85.5 & 84.2 & $5.5\times10^{-5}$ ETH & 366 \\
Celo & 9,775 & 8,822 & 8,593 & 0.9 & 0.7 & 0.050 CELO & 506 \\
Gnosis & 4,113 & 3,953 & 46 & 95.7 & 43.5 & $3.3\times10^{-8}$ xDAI & 405 \\
Avalanche & 1,804 & 50 & 12 & 75.0 & 25.0 & $2.4\times10^{-4}$ AVAX & 415 \\
Arbitrum & 1,305 & 1,006 & 671 & 98.4 & 98.1 & $1.1\times10^{-5}$ ETH & 528 \\
Polygon & 611 & 407 & 51 & 66.7 & 9.8 & 0.101 POL & 345 \\
Optimism & 537 & 437 & 6 & 66.7 & 50.0 & $4.6\times10^{-7}$ ETH & 307 \\
Mantle & 144 & 21 & 7 & 57.1 & 42.9 & 0.017 MNT & 121 \\
Metis & 138 & 2 & 2 & 100.0 & 100.0 & $2.8\times10^{-3}$ METIS & 138 \\
Linea & 115 & 4 & 4 & 75.0 & 75.0 & $9.6\times10^{-6}$ ETH & 115 \\
Scroll & 108 & 3 & 3 & 66.7 & 66.7 & $3.6\times10^{-8}$ ETH & 108 \\
\midrule
All chains & 401,149 & 223,237 & 32,602 & 20.4 & 18.4 & & \\

%% file: tables/tab_typology.tex
One-off inline listings, mostly mass templates & 141,286 & 149,496 & 1 & 0 & 0.0 & 14 & 0 & -- \\
One-off hosted listings, mostly mass templates & 75,887 & 89,098 & 1 & 0 & 0.0 & 3 & 0 & -- \\
Custom wallet, no profile link & 21,291 & 27,416 & 1 & 0 & 0.0 & 8 & 0 & -- \\
Transferred listings with a custom wallet & 14,077 & 14,675 & 1 & 0 & 0.6 & 95 & 55 & 57.9 \\
Small holders that claim a protocol & 17,356 & 19,243 & 1 & 0 & 99.1 & 19,078 & 2,596 & 13.6 \\
Multi-listing portfolios & 3,522 & 61,789 & 3 & 0 & 18.4 & 11,391 & 1,444 & 12.7 \\
Batch minters & 315 & 39,432 & 4 & 97 & 5.1 & 2,013 & 1,895 & 94.1 \\
\midrule
All owners & 273,734 & 401,149 & & & 8.1 & 32,602 & 5,990 & 18.4 \\

%% file: tables/tab_concentration.tex
All listings & 273,734 & 12.4 & 29 & 3,458 & 84.7 & 2,581 &  &  &  \\
Protocol claims & 18,200 & 34.6 & 496 & 974 & 90.5 & 2,722 & 819 & 94.3 & 2,800 \\
Live endpoint (S8) & 3,043 & 36.5 & 438 & 317 & 84.1 & 1,553 & 258 & 89.5 & 1,808 \\
Agent-like endpoint (S9) & 2,814 & 35.0 & 522 & 211 & 89.4 & 1,901 & 166 & 93.5 & 2,144 \\

%% file: tables/tab_memorization.tex
Random folds, boosted trees & 0.998 & 1.000 & 1.000 & 0.999 & 1.000 & 1.000 \\
Owner-grouped folds, boosted trees & 0.993 & 0.998 & 0.996 & 0.976 & 0.995 & 0.953 \\
Operator-grouped folds, boosted trees & 0.518 & 0.669 & 0.664 & 0.258 & 0.455 & 0.285 \\
Operator-grouped folds, logistic & 0.297 & 0.529 & 0.303 & 0.150 & 0.278 & 0.285 \\
Operator-grouped folds, chain rate & 0.278 & 0.300 & 0.493 & 0.333 & 0.367 & 0.480 \\
\midrule
Share of positive claims & 0.204 & & & 0.184 & & \\

%% file: tables/tab_operator_models.tex
\multicolumn{7}{l}{\textit{Live seller, mc\_t2 (819 sellers)}} \\
\quad Random score & 0.311 & 0.024 & 0.497 & 0.303 & 0.202 & 0.444 \\
\quad Chain rate & 0.400 & 0.008 & 0.584 & 0.450 & 0.300 & 0.118 \\
\quad Logistic & 0.671 & 0.018 & 0.808 & 0.754 & 0.503 & 0.339 \\
\quad Boosted trees & 0.738 & 0.014 & 0.861 & 0.789 & 0.526 & 0.241 \\
\multicolumn{7}{l}{\textit{Agent-like seller, mc\_t2 (819 sellers)}} \\
\quad Random score & 0.197 & 0.015 & 0.502 & 0.188 & 0.199 & 0.381 \\
\quad Chain rate & 0.249 & 0.012 & 0.577 & 0.296 & 0.314 & 0.117 \\
\quad Logistic & 0.596 & 0.012 & 0.873 & 0.613 & 0.648 & 0.199 \\
\quad Boosted trees & 0.714 & 0.016 & 0.915 & 0.654 & 0.692 & 0.177 \\
\multicolumn{7}{l}{\textit{Live seller, mc\_t1 replication (1,085 sellers)}} \\
\quad Chain rate & 0.381 & 0.003 & 0.607 & 0.473 & 0.368 & 0.126 \\
\quad Boosted trees & 0.773 & 0.011 & 0.887 & 0.766 & 0.596 & 0.307 \\
\multicolumn{7}{l}{\textit{Agent-like seller, mc\_t1 replication (1,085 sellers)}} \\
\quad Chain rate & 0.220 & 0.007 & 0.598 & 0.303 & 0.396 & 0.167 \\
\quad Boosted trees & 0.765 & 0.006 & 0.933 & 0.587 & 0.767 & 0.144 \\

%% file: tables/tab_signals.tex
Declares MCP & 14,930 & 31.1 & 11.4 & 538 & 31.8 & 26.7 \\
Declares A2A & 27,467 & 11.4 & 68.9 & 418 & 41.6 & 18.0 \\
Declares OASF & 9,994 & 3.7 & 27.8 & 187 & 35.3 & 28.5 \\
Declares x402 payment & 247 & 88.3 & 19.9 & 33 & 63.6 & 28.6 \\
Declares an agent-wallet service & 9,896 & 13.8 & 23.3 & 54 & 61.1 & 27.8 \\
Sets a custom agent wallet & 8,568 & 15.0 & 22.4 & 33 & 60.6 & 28.8 \\
Has independent feedback & 9,220 & 12.1 & 23.8 & 458 & 34.7 & 24.1 \\
Profile on IPFS & 3,577 & 89.6 & 11.9 & 229 & 23.1 & 32.7 \\
Profile on HTTPS & 17,357 & 14.9 & 26.8 & 91 & 80.2 & 23.8 \\
Profile inline (data URI) & 11,666 & 7.5 & 27.6 & 524 & 25.0 & 39.0 \\

%% file: tables/tab_loco.tex
Base & 615 & 152 & 0.247 & 0.515 & 95 & 0.154 & 0.461 \\
Ethereum & 69 & 26 & 0.377 & 0.737 & 18 & 0.261 & 0.600 \\
BNB Smart Chain & 68 & 25 & 0.368 & 0.557 & 20 & 0.294 & 0.355 \\
Celo & 44 & 30 & 0.682 & 0.885 & 15 & 0.341 & 0.683 \\

%% file: tables/tab_outcomes.tex
HTTPS & 21,034 & 18,587 & 131 & 1,951 & 365 & 11.6 \\
IPFS & 3,702 & 2,707 & 995 & 0 & 0 & 26.9 \\
HTTP & 4 & 3 & 1 & 0 & 0 & 25.0 \\
\midrule
All pointers & 24,740 & 21,297 & 1,127 & 1,951 & 365 & 13.9 \\
All registrations & 26,265 & 22,699 & 1,248 & 1,953 & 365 & 13.6 \\

%% file: tables/tab_budget.tex
\multicolumn{8}{l}{\textit{Template-grouped folds}} \\
\quad Random & 350.6 & 10.2 & 10.2 & 10.4 & 9.2 & 10.3 & 9.9 \\
\quad Chain--scheme rule & 1,247.6 & 36.2 & 78.2 & 0.1 & 100.0 & 25.4 & 7.9 \\
\quad Logistic & 1,706.0 & 49.5 & 12.6 & 61.5 & 100.0 & 16.6 & 14.0 \\
\quad Boosted trees & 2,355.8 & 68.4 & 41.8 & 77.9 & 99.7 & 47.8 & 21.5 \\
\multicolumn{8}{l}{\textit{Operator-grouped folds}} \\
\quad Random & 342.4 & 9.9 & 9.7 & 10.2 & 9.4 & 10.3 & 9.9 \\
\quad Chain--scheme rule & 783.0 & 22.7 & 37.0 & 0.0 & 100.0 & 1.1 & 7.9 \\
\quad Logistic & 812.8 & 23.6 & 48.3 & 5.2 & 45.4 & 5.5 & 2.9 \\
\quad Boosted trees & 806.8 & 23.4 & 57.2 & 0.2 & 43.3 & 28.7 & 13.5 \\

%% file: references.bib
@article{akerlof1970,
  author  = {Akerlof, George A.},
  title   = {The Market for ``Lemons'': Quality Uncertainty and the Market Mechanism},
  journal = {Quarterly Journal of Economics},
  volume  = {84},
  number  = {3},
  pages   = {488--500},
  year    = {1970}
}

@article{spence1973,
  author  = {Spence, Michael},
  title   = {Job Market Signaling},
  journal = {Quarterly Journal of Economics},
  volume  = {87},
  number  = {3},
  pages   = {355--374},
  year    = {1973}
}

@article{rothschild1976,
  author  = {Rothschild, Michael and Stiglitz, Joseph},
  title   = {Equilibrium in Competitive Insurance Markets: An Essay on the Economics of Imperfect Information},
  journal = {Quarterly Journal of Economics},
  volume  = {90},
  number  = {4},
  pages   = {629--649},
  year    = {1976}
}

@article{dranove2010,
  author  = {Dranove, David and Jin, Ginger Zhe},
  title   = {Quality Disclosure and Certification: Theory and Practice},
  journal = {Journal of Economic Literature},
  volume  = {48},
  number  = {4},
  pages   = {935--963},
  year    = {2010}
}

@article{lewis2011,
  author  = {Lewis, Gregory},
  title   = {Asymmetric Information, Adverse Selection and Online Disclosure: The Case of {eBay} Motors},
  journal = {American Economic Review},
  volume  = {101},
  number  = {4},
  pages   = {1535--1546},
  year    = {2011},
  doi     = {10.1257/aer.101.4.1535}
}

@article{dellarocas2003,
  author  = {Dellarocas, Chrysanthos},
  title   = {The Digitization of Word of Mouth: Promise and Challenges of Online Feedback Mechanisms},
  journal = {Management Science},
  volume  = {49},
  number  = {10},
  pages   = {1407--1424},
  year    = {2003}
}

@article{tadelis2016,
  author  = {Tadelis, Steven},
  title   = {Reputation and Feedback Systems in Online Platform Markets},
  journal = {Annual Review of Economics},
  volume  = {8},
  pages   = {321--340},
  year    = {2016},
  doi     = {10.1146/annurev-economics-080315-015325}
}

@article{einav2016,
  author  = {Einav, Liran and Farronato, Chiara and Levin, Jonathan},
  title   = {Peer-to-Peer Markets},
  journal = {Annual Review of Economics},
  volume  = {8},
  pages   = {615--635},
  year    = {2016}
}

@article{luca2016,
  author  = {Luca, Michael and Zervas, Georgios},
  title   = {Fake It till You Make It: Reputation, Competition, and {Yelp} Review Fraud},
  journal = {Management Science},
  volume  = {62},
  number  = {12},
  pages   = {3412--3427},
  year    = {2016},
  doi     = {10.1287/mnsc.2015.2304}
}

@article{mayzlin2014,
  author  = {Mayzlin, Dina and Dover, Yaniv and Chevalier, Judith},
  title   = {Promotional Reviews: An Empirical Investigation of Online Review Manipulation},
  journal = {American Economic Review},
  volume  = {104},
  number  = {8},
  pages   = {2421--2455},
  year    = {2014}
}

@article{cong2019,
  author  = {Cong, Lin William and He, Zhiguo},
  title   = {Blockchain Disruption and Smart Contracts},
  journal = {Review of Financial Studies},
  volume  = {32},
  number  = {5},
  pages   = {1754--1797},
  year    = {2019}
}

@article{catalini2020,
  author  = {Catalini, Christian and Gans, Joshua S.},
  title   = {Some Simple Economics of the Blockchain},
  journal = {Communications of the {ACM}},
  volume  = {63},
  number  = {7},
  pages   = {80--90},
  year    = {2020}
}

@article{howell2020,
  author  = {Howell, Sabrina T. and Niessner, Marina and Yermack, David},
  title   = {Initial Coin Offerings: Financing Growth with Cryptocurrency Token Sales},
  journal = {Review of Financial Studies},
  volume  = {33},
  number  = {9},
  pages   = {3925--3974},
  year    = {2020}
}

@article{fisch2019,
  author  = {Fisch, Christian},
  title   = {Initial Coin Offerings ({ICOs}) to Finance New Ventures},
  journal = {Journal of Business Venturing},
  volume  = {34},
  number  = {1},
  pages   = {1--22},
  year    = {2019}
}

@misc{halaburda2024,
  author       = {Halaburda, Hanna and Livshits, Ben and Yaish, Aviv},
  title        = {Platform Building with Fake Users: On Airdrop Farmers and Activity Procurement},
  year         = {2024},
  howpublished = {arXiv:2407.01176},
  url          = {https://arxiv.org/abs/2407.01176}
}

@misc{rothschild2025,
  author       = {Rothschild, David M. and Mobius, Markus and Hofman, Jake M. and Dillon, Eleanor W. and Goldstein, Daniel G. and Immorlica, Nicole and Jaffe, Sonia and Lucier, Brendan and Slivkins, Aleksandrs and Vogel, Matthew},
  title        = {The Agentic Economy},
  year         = {2025},
  howpublished = {arXiv:2505.15799},
  url          = {https://arxiv.org/abs/2505.15799}
}

@misc{hadfield2025,
  author       = {Hadfield, Gillian K. and Koh, Andrew},
  title        = {An Economy of {AI} Agents},
  year         = {2025},
  howpublished = {arXiv:2509.01063},
  url          = {https://arxiv.org/abs/2509.01063}
}

@misc{ehtesham2025,
  author       = {Ehtesham, Abul and Singh, Aditi and Gupta, Gaurav Kumar and Kumar, Saket},
  title        = {A Survey of Agent Interoperability Protocols: Model Context Protocol ({MCP}), Agent Communication Protocol ({ACP}), Agent-to-Agent Protocol ({A2A}), and Agent Network Protocol ({ANP})},
  year         = {2025},
  howpublished = {arXiv:2505.02279},
  url          = {https://arxiv.org/abs/2505.02279}
}

@misc{guo2025,
  author       = {Guo, Hechuan and Hao, Yongle and Zhang, Yue and Xu, Minghui and Lv, Peizhuo and Chen, Jiezhi and Cheng, Xiuzhen},
  title        = {A Measurement Study of {Model Context Protocol} Ecosystem},
  year         = {2025},
  howpublished = {arXiv:2509.25292},
  url          = {https://arxiv.org/abs/2509.25292}
}

@misc{sohail2026,
  author       = {Sohail, Muhammad Abdullah},
  title        = {Characterizing Network Centralization and Observability in the Remote {MCP} Ecosystem},
  year         = {2026},
  howpublished = {arXiv:2609.19100},
  url          = {https://arxiv.org/abs/2609.19100}
}

@misc{erc8004,
  author       = {{De Rossi}, Marco and Crapis, Davide and Ellis, Jordan and Reppel, Erik},
  title        = {{ERC-8004}: Trustless Agents},
  year         = {2025},
  howpublished = {Ethereum Request for Comments 8004 (draft)},
  url          = {https://eips.ethereum.org/EIPS/eip-8004}
}

@misc{kadochnikov2026,
  author       = {Kadochnikov, Nikita N.},
  title        = {{ERC-8004} Agent Identity Registrations across 13 {EVM} Networks: Two Snapshots with Endpoint Liveness Probes (v2.0.0)},
  year         = {2026},
  howpublished = {Zenodo dataset, CC0 1.0},
  doi          = {10.5281/zenodo.22047444},
  url          = {https://doi.org/10.5281/zenodo.22047444}
}

@misc{kadochnikov2026code,
  author       = {Kadochnikov, Nikita N.},
  title        = {{ERC-8004} Registry Snapshots: Collection and Scoring Code, Release v2.0.0},
  year         = {2026},
  howpublished = {Software repository},
  url          = {https://github.com/k-nikita-n/erc8004-registry-snapshots/tree/v2.0.0}
}

@article{liu2026,
  author  = {Liu, Yulin},
  title   = {A Dataset of Early Blockchain-Registered {AI} Agents on {Ethereum}},
  journal = {Scientific Data},
  volume  = {13},
  pages   = {1650},
  year    = {2026},
  doi     = {10.1038/s41597-026-08008-2}
}

@article{mafrur2026,
  author  = {Mafrur, Rischan and Khusumanegara, Priagung},
  title   = {From Agent Identity to Agent Economy: Measuring the Operational Readiness of {ERC-8004} {AI} Agents},
  journal = {Journal of FinTech and Digital Assets},
  volume  = {1},
  number  = {2},
  pages   = {69--88},
  year    = {2026},
  doi     = {10.34900/jfda.v1i2.1411}
}

@misc{xiong2026,
  author       = {Xiong, Xihan and Li, Zelin and Wei, Wei and Wang, Qin and Knottenbelt, William and Wang, Zhipeng},
  title        = {Can Trustless Agents Be Trusted? An Empirical Study of the {ERC-8004} Decentralized {AI} Agent Ecosystem},
  year         = {2026},
  howpublished = {arXiv:2606.26028v3},
  url          = {https://arxiv.org/abs/2606.26028}
}

@inproceedings{douceur2002,
  author    = {Douceur, John R.},
  title     = {The {Sybil} Attack},
  booktitle = {Peer-to-Peer Systems (IPTPS 2002)},
  series    = {Lecture Notes in Computer Science},
  volume    = {2429},
  pages     = {251--260},
  publisher = {Springer},
  year      = {2002},
  doi       = {10.1007/3-540-45748-8_24}
}

@inproceedings{victor2020,
  author    = {Victor, Friedhelm},
  title     = {Address Clustering Heuristics for {Ethereum}},
  booktitle = {Financial Cryptography and Data Security (FC 2020)},
  series    = {Lecture Notes in Computer Science},
  volume    = {12059},
  publisher = {Springer},
  year      = {2020},
  doi       = {10.1007/978-3-030-51280-4_33}
}

@inproceedings{zhou2024,
  author    = {Zhou, Chenyu and Chen, Hongzhou and Wu, Hao and Zhang, Junyu and Cai, Wei},
  title     = {{ARTEMIS}: Detecting Airdrop Hunters in {NFT} Markets with a Graph Learning System},
  booktitle = {Proceedings of the ACM Web Conference 2024},
  year      = {2024}
}

@inproceedings{wang2023,
  author    = {Wang, Ziwei and Gao, Jiashi and Wei, Xuetao},
  title     = {Do {NFTs}' Owners Really Possess Their Assets? A First Look at the {NFT}-to-Asset Connection Fragility},
  booktitle = {Proceedings of the ACM Web Conference 2023},
  pages     = {2099--2109},
  year      = {2023}
}

@inproceedings{das2022,
  author    = {Das, Dipanjan and Bose, Priyanka and Ruaro, Nicola and Kruegel, Christopher and Vigna, Giovanni},
  title     = {Understanding Security Issues in the {NFT} Ecosystem},
  booktitle = {Proceedings of the 2022 ACM SIGSAC Conference on Computer and Communications Security (CCS)},
  year      = {2022}
}

@article{klein2014,
  author  = {Klein, Martin and Van de Sompel, Herbert and Sanderson, Robert and Shankar, Harihar and Balakireva, Lyudmila and Zhou, Ke and Tobin, Richard},
  title   = {Scholarly Context Not Found: One in Five Articles Suffers from Reference Rot},
  journal = {PLoS ONE},
  volume  = {9},
  number  = {12},
  pages   = {e115253},
  year    = {2014}
}

@article{cho2003,
  author  = {Cho, Junghoo and Garcia-Molina, Hector},
  title   = {Effective Page Refresh Policies for Web Crawlers},
  journal = {ACM Transactions on Database Systems},
  volume  = {28},
  number  = {4},
  pages   = {390--426},
  year    = {2003},
  doi     = {10.1145/958942.958945}
}

@misc{busafekete2025,
  author       = {Busa-Fekete, R{\'o}bert and Zimmert, Julian and Gy{\"o}rgy, Andr{\'a}s and Qiu, Linhai and Sung, Tzu-Wei and Shen, Hao and Choi, Hyomin and Subramaniam, Sharmila and Xiao, Li},
  title        = {A Scalable Crawling Algorithm Utilizing Noisy Change-Indicating Signals},
  year         = {2025},
  howpublished = {arXiv:2502.02430},
  url          = {https://arxiv.org/abs/2502.02430}
}

@article{mullainathan2017,
  author  = {Mullainathan, Sendhil and Spiess, Jann},
  title   = {Machine Learning: An Applied Econometric Approach},
  journal = {Journal of Economic Perspectives},
  volume  = {31},
  number  = {2},
  pages   = {87--106},
  year    = {2017}
}

@article{athey2019,
  author  = {Athey, Susan and Imbens, Guido W.},
  title   = {Machine Learning Methods That Economists Should Know About},
  journal = {Annual Review of Economics},
  volume  = {11},
  pages   = {685--725},
  year    = {2019}
}

@article{kleinberg2015,
  author  = {Kleinberg, Jon and Ludwig, Jens and Mullainathan, Sendhil and Obermeyer, Ziad},
  title   = {Prediction Policy Problems},
  journal = {American Economic Review},
  volume  = {105},
  number  = {5},
  pages   = {491--495},
  year    = {2015}
}

@article{chernozhukov2018,
  author  = {Chernozhukov, Victor and Chetverikov, Denis and Demirer, Mert and Duflo, Esther and Hansen, Christian and Newey, Whitney and Robins, James},
  title   = {Double/Debiased Machine Learning for Treatment and Structural Parameters},
  journal = {Econometrics Journal},
  volume  = {21},
  number  = {1},
  pages   = {C1--C68},
  year    = {2018}
}

@article{kapoor2023,
  author  = {Kapoor, Sayash and Narayanan, Arvind},
  title   = {Leakage and the Reproducibility Crisis in Machine-Learning-Based Science},
  journal = {Patterns},
  volume  = {4},
  number  = {9},
  pages   = {100804},
  year    = {2023}
}

@article{roberts2017,
  author  = {Roberts, David R. and Bahn, Volker and Ciuti, Simone and Boyce, Mark S. and Elith, Jane and Guillera-Arroita, Gurutzeta and Hauenstein, Severin and Lahoz-Monfort, Jos{\'e} J. and Schr{\"o}der, Boris and Thuiller, Wilfried and Warton, David I. and Wintle, Brendan A. and Hartig, Florian and Dormann, Carsten F.},
  title   = {Cross-Validation Strategies for Data with Temporal, Spatial, Hierarchical, or Phylogenetic Structure},
  journal = {Ecography},
  volume  = {40},
  number  = {8},
  pages   = {913--929},
  year    = {2017},
  doi     = {10.1111/ecog.02881}
}

@article{saito2015,
  author  = {Saito, Takaya and Rehmsmeier, Marc},
  title   = {The Precision-Recall Plot Is More Informative than the {ROC} Plot When Evaluating Binary Classifiers on Imbalanced Datasets},
  journal = {PLoS ONE},
  volume  = {10},
  number  = {3},
  pages   = {e0118432},
  year    = {2015}
}

@article{lundberg2020,
  author  = {Lundberg, Scott M. and Erion, Gabriel and Chen, Hugh and DeGrave, Alex and Prutkin, Jordan M. and Nair, Bala and Katz, Ronit and Himmelfarb, Jonathan and Bansal, Nisha and Lee, Su-In},
  title   = {From Local Explanations to Global Understanding with Explainable {AI} for Trees},
  journal = {Nature Machine Intelligence},
  volume  = {2},
  number  = {1},
  pages   = {56--67},
  year    = {2020}
}

@inproceedings{ke2017,
  author    = {Ke, Guolin and Meng, Qi and Finley, Thomas and Wang, Taifeng and Chen, Wei and Ma, Weidong and Ye, Qiwei and Liu, Tie-Yan},
  title     = {{LightGBM}: A Highly Efficient Gradient Boosting Decision Tree},
  booktitle = {Advances in Neural Information Processing Systems 30},
  pages     = {3146--3154},
  year      = {2017}
}

@article{pedregosa2011,
  author  = {Pedregosa, Fabian and Varoquaux, Ga{\"e}l and Gramfort, Alexandre and Michel, Vincent and Thirion, Bertrand and Grisel, Olivier and Blondel, Mathieu and Prettenhofer, Peter and Weiss, Ron and Dubourg, Vincent and Vanderplas, Jake and Passos, Alexandre and Cournapeau, David and Brucher, Matthieu and Perrot, Matthieu and Duchesnay, {\'E}douard},
  title   = {Scikit-learn: Machine Learning in {P}ython},
  journal = {Journal of Machine Learning Research},
  volume  = {12},
  pages   = {2825--2830},
  year    = {2011}
}
